%% file: Feedback_EP_draft_v6.tex
\documentclass[aps,prl,reprint,superscriptaddress,amsmath,amssymb,longbibliography]{revtex4-2}

\usepackage{graphicx}      
\usepackage{dcolumn}       
\usepackage{bm}            
\usepackage{xcolor}        
\usepackage{hyperref}      
\usepackage{physics}     
\usepackage{mathtools}     

\hypersetup{
colorlinks=true,
linkcolor=blue,
citecolor=blue,
urlcolor=blue
}

\begin{document}

\title{Feedback control of exceptional points and topological phases}

\author{R. D. McKenzie}
\email{ryan.mckenzie@umanitoba.ca}
\affiliation{Department of Physics and Astronomy, University of Manitoba, Winnipeg, Canada}

\author{R. L. Stamps}
\affiliation{Department of Physics and Astronomy, University of Manitoba, Winnipeg, Canada}
\date{\today}

\begin{abstract}
	Non-Hermitian physics describes open systems that exhibit gain, loss, or dissipative couplings due to interactions with an environment and, in both quantum and classical physics, feedback is a ubiquitous control mechanism. Exceptional points are spectral degeneracies unique to non-Hermitian systems at which eigenstates coalesce. Their topological structure and sensitivity to perturbations have caused considerable excitement, with applications including high sensitivity detection and topological state transfer; however, tuning a system to an exceptional point typically requires precise control of a system's parameters. In this letter we consider a paradigmatic model consisting of a photonic resonator coupled to an auxiliary bosonic mode and show that gain and a phase shift in a time-delayed coherent feedback loop can be used to obtain exceptional points for any given system parameters. Furthermore, we show the exceptional points separate distinct topological phases of the system that can be characterized geometrically by an eigenvalue surface. This provides a general framework for characterizing topological phases in a bosonic system with time-delayed feedback.

\end{abstract}

\maketitle


In non-Hermitian physics \cite{Rotter2009, Ashida2020, Hurst2022, Xiao2025}, exceptional point (EP) degeneracies are a topic of intense theoretical and experimental interest \cite{Berry2004, Heiss2004, Heiss2012, Miri2019}. Their sensitivity to perturbations has led to the development of enhanced sensing technologies \cite{Wiersig2014, WiersigReview, Wu2025, Wiersig2026}, and by varying a system's parameters in a control loop around an EP one can achieve topological state transfer in which energy is transferred between modes in a robust manner \cite{Dembowski2001, Dembowski2004, Lefebvre2009, Uzdin2011, Doppler2016, Xu2016, Schumer2022, ZhangModeSwitch, Lu2025, Lambert2025}. Tuning a system to, or around, an EP requires precise control of the system's parameters posing an experimental challenge. One may overcome this limitation by making use of coherent feedback control \cite{Lloyd2000, Bechhoefer2005, WisemanMilburnBook}.

Coherent feedback control has found a range of applications including entanglement generation and quantum computation \cite{Zhou2015, Pichler2017}, enhanced squeezing \cite{Gough2009, Iida2012, Nemet2016, Kraft2016}, ground-state cooling \cite{Ernzer2023, Du2025}, improved single-photon-sources \cite{Crowder2024}, and the achievement strong magnon-phonon-photon coupling in a hybrid system \cite{Ebrahimi2026}. By introducing gain and a phase shift to a coherent feedback loop, one obtains frequency and linewdith control of the cavity mode \cite{Rossi2018, Goryachev2019}. This control is sufficient to obtain an EP, or tune a system around an EP, regardless of the system's other parameters.

In this letter we consider a paradigmatic model consisting of a two port photonic resonator coupled to an auxiliary bosonic mode. Output from the driven resonator is fed back into the system with gain, a phase shift, and time delay. The phase shift $\phi$ acts as a periodic synthetic dimension and, with zero time delay, there are several different topological phases that can be uniquely characterized by their braid degree \cite{Wang2021nat}, a topological invariant that distinguishes different knottings of the complex energy bands. The analysis of the topological phases present in non-Hermitian systems is essential for advancing non-Hermitian band theory \cite{Wojcik2020, Hu2021, Li2021, Wang2021nat, Wang2021sci, Wojcik2022, Zhang2023, Rao2024}, and, more generally, to deepen our understanding of non-equilibrium phases and phase transitions \cite{Bergholtz2021, Ding2022review, Banerjee2023, Xue2026}.

With time delay the system is non-Markovian, and frequency dependent constructive and destructive interference generates a frequency comb; one has an infinite set of feedback induced modes (pseudo-modes), the spacing of which can be adjusted with the time delay. Moreover, the gain and phase shift in the feedback loop can be used to tune the system to a non-Markovian EP \cite{Wilkey2023, Wilkey2023EP, Shen2026, Longhi2026} separating regions of parameter space having distinct complex band structures. Due to the infinite set of modes, characterizing the topological phases by their braid degree is not straightforward. One may, however, characterize the system making use of an eigenvalue surface. The critical points of the surface correspond to exceptional points at which its topology changes. This extends the topological classification of non-Hermitian systems to the non-Markovian regime.

\textbf{The System:} We consider the Hamiltonian ($\hbar=1$)
\begin{align}
	\label{eq:Hsys}
	\mathcal{H}_{sys} = \omega_a &a^{\dag} a   
	+ \omega_m m^{\dag} m + g (a^{\dag} m + a m^{\dag}),
\end{align}
describing a photonic resonator mode with frequency $\omega_a$ coupled to a secondary bosonic mode with frequency $\omega_m$. The coupling $g$ is assumed to be sufficiently weak for the rotating wave approximation to be applicable. The secondary mode could be a magnon or another photonic resonator. 

The resonator has input and output ports with system-bath couplings $\kappa$. The damping of the resonator mode is $\gamma_a = \gamma_{int}+\gamma_{\kappa}$, where $\gamma_{int}$ is the intrinsic damping of the mode and $\gamma_{\kappa}$ is damping from the resonator ports, and the secondary mode has damping $\gamma_m$. Using input-output theory \cite{GardinerCollett, GardinerZollerBook}, we derive the equations governing the system dynamics and the $S$-matrix. Details of the input-output calculation are provided in Supplemental Note \ref{ap:IO}.

An $S$-matrix determines transmission and reflection. With input to port one, the output at port two is given by $b_2^{OUT}=S_{21}b_1^{IN}$, with
\begin{align}
	\label{eq:S21}
	S_{21}(\omega) &= 
	\frac{-i 2\pi \kappa^2 (\omega-z_m)}{(\omega-z_{mp}^+)(\omega-z_{mp}^-)}
	\\ \nonumber
	&\text{with} \quad 
	z_{mp}^{\pm} = \frac{z_m+z_a}{2} \pm \frac{1}{2} \sqrt{(z_m-z_a)^2+4g^2}, 
\end{align}
where $z_{a,m} = \omega_{a,m} - i\gamma_{a,m}/2$. The poles of $S_{21}$ correspond to the resonant frequenies at which light is transmitted through the system, and the zero at $z_m$ is an antimode (or antiresonance) caused by destructive interference between the modes.

\begin{figure}[htp]
	\centering       
	\mbox{\includegraphics[width=8.5cm]{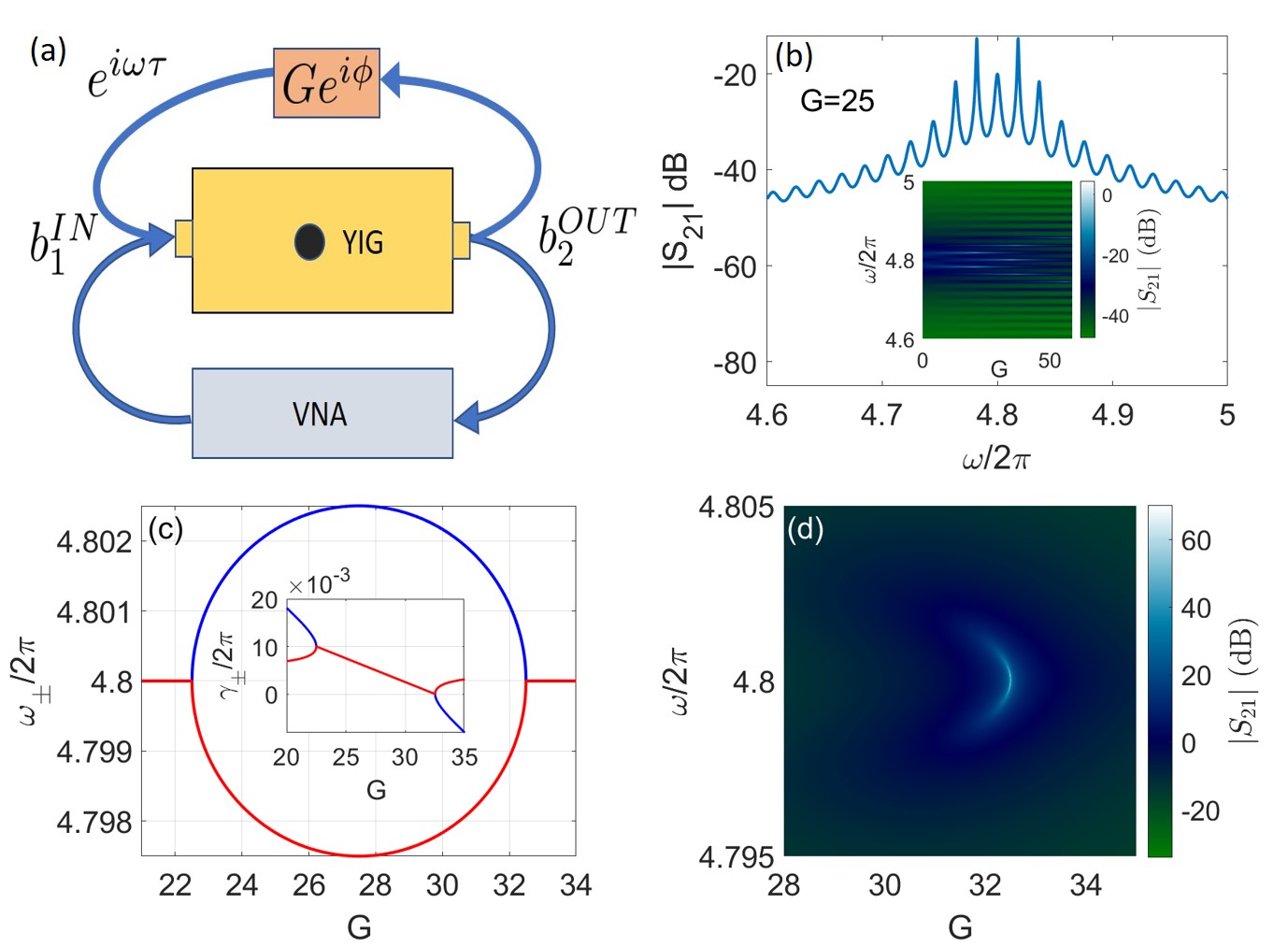}}   
	\caption{(a) Schematic diagram showing a possible experimental setup. The secondary bosonic mode is the Kittel mode of a YIG sphere (the black circle) that sits inside a microwave resonator. The vector network analyzer (VNA) supplies input at port one ($b_1^{IN}$) and measures output at port two ($b_2^{OUT}$). The output is fed back into the system through an amplifier and a phase shifter supplying gain $G$ and a phase shift of $e^{i\phi}$. An additional phase factor of $e^{i\omega\tau}$ is caused by delay in the feedback loop. (b) Feedback generates a frequency comb.
		In the inset, we show the transmission as a function of gain for modes with frequencies $\omega_{a,m}=4.8/2\pi$ GHz and dampings $\gamma_a/2\pi=30$ MHz and $\gamma_m/2\pi = 10$ MHz. The coupling between modes is $g/2\pi=10$ MHz, the phase shift in the feedback loop is $\phi=\pi$, and the time delay is $\tau=50$ ns. The frequency cut is shown with the gain fixed at $G=25$.		
		In parts (c) and (d) the coupling is reduced to $g=2.5$ MHz and the time delay is $\tau=0$. This puts an EP at the loss-gain threshold where it shows up as an easily discernible spectral feature.}
	\label{fig:FreqComb}
\end{figure}

Feeding the output signal at port two back into port one with time delay $\tau$ introduces a self-energy correction to the cavity mode. An amplifier and phase shifter are introduced to the feedback loop leading to a gain of $G$ and a phase shift of $\phi$. These control parameters allow for frequency and linewidth control of the cavity mode allowing for EP tuning. Assuming a YIG sphere in a cavity, a schematic of the setup is shown in Fig. \ref{fig:FreqComb}(a). In frequency space, the total input signal is
\begin{align}
	b_1^{IN}(\omega) = b_{1,ext}^{IN}(\omega) 
	+ G e^{i\phi} e^{i\omega \tau} b_2^{OUT}(\omega), 
\end{align}
where $b_{1,ext}^{IN}$ is the drive field applied to port one, and $b_2^{OUT}$ is the output from port two. The frequency dependent phase factor $e^{i\omega \tau}$ is due to time delay in the feedback loop. The system's response to the external drive field in the presence of feedback is defined by  $b_2^{OUT}=S_{21}^{fb}b_{1,ext}^{IN}$; one finds that
\begin{align} 
	\label{eq:S21fb}
	S_{21}^{fb} = \frac{S_{21}}{1-G e^{i\phi} e^{i \omega \tau} S_{21}}.
\end{align}
There is a critical value of the gain below which the system is stable; above this point the system may begin to self oscillate and mode saturation and other nonlinear effects must be accounted for. 

In what follows, we assume the system is stable and analyze exceptional points and topological phases neglecting corrections stemming from nonlinear effects. To understand the effects of feedback on the transmission we write $S_{21}^{fb}$ as
\begin{align}
	\label{eq:zpm}
	S_{21}^{fb}(\omega) &= \frac{-i 2\pi \kappa^2 (\omega-z_m)}
	{[\omega-z_+(\omega)][\omega-z_-(\omega)]}
	\\ \nonumber
	&\text{with} \quad 
	z_{\pm} = \frac{z_m+z_{fb}}{2} \pm \frac{1}{2}\sqrt{(z_m-z_{fb})^2+4g^2}.
\end{align}
This has the same form as Eq. (\ref{eq:S21}), the only difference being $z_a \rightarrow z_{fb} = z_a - i\Sigma$ where the feedback induced self-energy correction is
\begin{align}
	\Sigma(\omega) = 2 \pi \kappa^2 Ge^{i\phi}e^{i\omega \tau}.
\end{align}
An effective non-Hermitian Hamiltonian governing the mode dynamics is
\begin{align}
	\mathcal{H}_{eff} =  
	\left[ \begin{array}{cc}
		a^{\dag} &  m^{\dag}   \\
	\end{array} \right] M
	\left[ \begin{array}{c}
		a \\  m \end{array} \right], \quad
	M = \left[ \begin{array}{cc}
		z_{fb} &  g   \\
		g &  z_m   \\
	\end{array} \right],
\end{align}
where the eigenvalue equation $f(z) = \text{det}[z \mathbb{I} - M]=0$ corresponds to the poles of $S_{21}^{fb}$.

With zero time delay the gain and phase shift can be used to tune the frequency and linewidth of $z_a$. With time delay, the eigenvalue equation is transcendental due to frequency dependent phase factor $e^{i\omega\tau}$. One then has an infinite set of feedback induced pseudo-modes \cite{Longhi2026}. As noted by Longhi \cite{Longhi2026}, although we have an infinite set of modes, an eigenvalue degeneracy yields non-exponential relaxational behaviour constituting a universal dynamical signature of an EP.

The pseudo-modes are caused by interference between the multiple input signals stemming from the feedback loop, and for $\tau \gg 1/\omega$ a frequency comb develops caused by frequency dependent constructive or destructive interference. In Fig. \ref{fig:FreqComb}(b) we show the spectrum using realistic parameters in line with those of Ref. \cite{Smith2026}. With a time delay of $\tau=50$ ns the frequency comb is apparent; increasing the time delay reduces the spacing of the teeth and the gain in the feedback loop can be used to sharpen them. As the phase shift in the feedback loop is tuned the resonance peaks shift forward in frequency allowing the comb to be used to continuously scan a range of frequencies. This makes the system promising for spectroscopic applications.


\textbf{Exceptional Points:} 
A resonant EP$_n$ occurs when the eigenvalue equation satisfies $f(z)=f'(z)= \dots = f^{(n-1)}(z) = 0$ \cite{Wilkey2023EP, Longhi2026}. Setting $f(z)=f'(z)=0$ one obtains a cubic equation determining the complex frequencies at which a non-Markovian EP can occur \cite{Wilkey2023, Wilkey2023EP, Shen2026, Longhi2026} (see Supplemental Note \ref{ap:EE}). Having determined the complex EP frequencies $z_{EP}$, we may substitute them into $f(z_{EP})=0$ to obtain the critical values of the gain and the phase shift. Rearranging the eigenvalue equation leads to
\begin{align}
	\label{eq:H}
	&H(z_{EP}) = 2\pi \kappa^2 G e^{i \phi} 
	\\ \nonumber
	&\text{where}\qquad
	H(z) = \frac{i(z-z_{mp}^+)(z-z_{mp}^-)}{e^{iz \tau}(z-z_m)}.
\end{align}
As $H(z_{EP})$ is simply a complex number, for a given time delay and arbitrary system parameters one may use the gain and phase in the feedback loop to obtain an EP. Furthermore, with control of the coupling strength, $g$, an EP can be positioned at the loss-gain threshold of the system, above which the system may begin to self oscillate, as shown in Fig. \ref{fig:FreqComb}(c) and (d) for the $\tau=0$ case. Increasing the coupling strength increases the width of the region over which the linewidths of the modes are degenerate, and shifts the rightmost EP into the region where the modes exhibit gain and nonlinear effects become important opening up a wealth of novel phenomena \cite{Kominis2018, Benzaouia2022, Ji2023, Fischer2024, Gao2024, Gao2025, Du2026}, which lie beyond the scope of the present paper. 


\textbf{Topological Phases:} 
With zero time delay $S_{21}^{fb}$ has two poles that exhibit the square-root topology associated with an EP$_2$ at two critical values of the gain, $G_{c1}$ and $G_{c2}$. Below $G_{c1}$ and above $G_{c2}$, as $\phi=0 \rightarrow 2\pi$, the eigenvalues wind onto themselves exhibiting trivial monodromy. In the intermediate regime, $G_{c1}<G<G_{c2}$, the eigenvalues exhibit nontrivial monodromy, i.e., the eigenvalues wind onto one another as one tunes $\phi=0 \rightarrow 2\pi$ with $G$ fixed. Similar structure has been observed in the system analyzed in Ref. \cite{Rao2024}.

The three regions of the cylindrical parameter space $(G,\phi)$ separated by $G_{c1}$ and $G_{c2}$ are distinct topological phases having different photonic band structures. As for the coupled ring resonators studied in \cite{Wang2021nat}, one may use the braid degree to distinguish these phases \cite{Wang2021nat} (see Supplemental Note \ref{ap:EWN})
\begin{align}
	\label{eq:EWN}
	\nu(G) &= \frac{1}{2\pi i}\int_0^{2\pi} 
	d\phi \ \partial \phi \ln \text{det}[M-z_{ref}(\phi) \mathbb{I}] 
	\\ \nonumber
	&= \begin{cases}
		0 & \text{if} \quad G < G_{c1}=\frac{\gamma_{am}-4g}{4\pi\kappa^2} \\ 
		1 & \text{if} \quad G_{c1} < G < G_{c2} \\
		2 & \text{if} \quad G > G_{c2} =\frac{\gamma_{am}+4g}{4\pi\kappa^2},
	\end{cases}
\end{align}
where $\gamma_{am}=\gamma_a-\gamma_m$. The expressions for $G_{c1,2}$ were obtained assuming $\omega_a=\omega_m$; however, this is not required for EP tuning. As $\gamma_{am} \rightarrow 0$ one finds a single critical value of the gain at $G_c = g/\pi\kappa^2$. There are still a pair of exceptional points occurring at distinct critical values of the phase.

The reference point, $z_{ref}(\phi) =\text{Tr}[M]/2$, varies with phase which makes the braid degree distinct from the eigenvalue winding number which involves a fixed reference point \cite{Ding2022review}. We use the braid degree because a fixed reference point does not distinguish between the different topological phases when $G>G_{c2}$. As $\phi=0 \rightarrow 2\pi$ is a periodic parameter, the braid degree distinguishes topological phases with different knottings of the complex band structures, viewed as a function of $\phi$, about their average value $z_{ref}(\phi)$. With $\nu(G)=0$, the eigenvalues form a pair of loops enclosing disjoint areas of the complex frequency plane (they're unlinked). In the intermediate region, where $\nu(G)=1$, the eigenvalues form a single closed loop (an unknot), and with $\nu(G)=2$ the eigenvalues loop through each other forming a Hopf link. 

With time delay, the system is non-Markovian, and the infinite set of pseudomodes make characterization of the system by the braid degree problematic. However, we show that the topology of a surface formed by the eigenvalues can be used to distinguish regions of parameter space having distinct complex band structures.

\begin{figure}[htp]
	\centering       
	\mbox{\includegraphics[width=8.5cm]{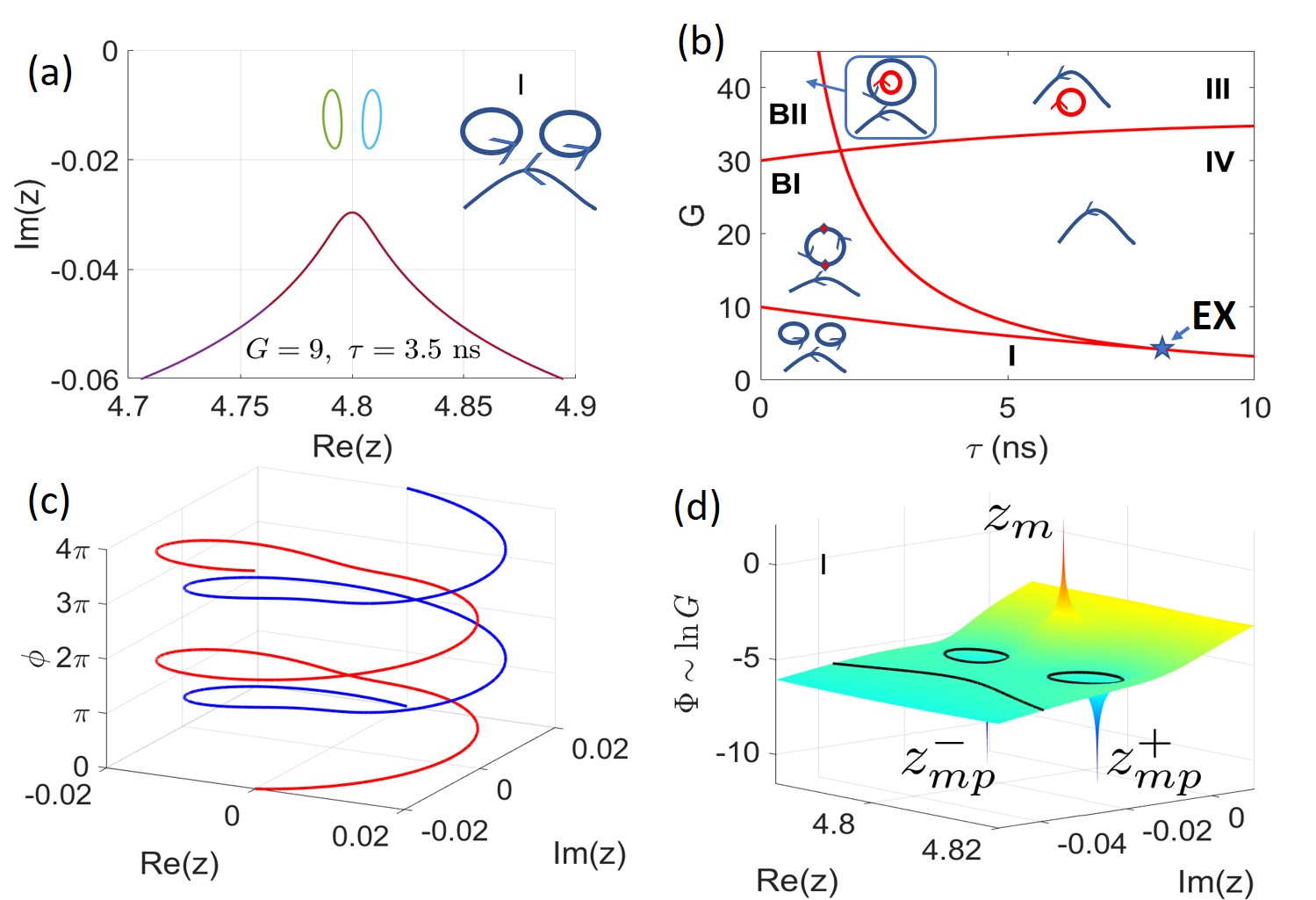}}   
	\caption{Complex eigenvalues (a) plotted in the plane as the phase in the feedback loop is tuned from $\phi=0 \rightarrow 2\pi$. We consider the same system parameters as in Fig \ref{fig:FreqComb}. In (b), we show a topological phase diagram with the red lines corresponding to the critical values of gain and time delay at which exceptional points occur. Each region of the phase diagram has a distinct complex band structure represented schematically by the diagrams. Part (c) shows the complex eigenvalues relative to their average value in region \textbf{BII} where they are knotted into a Hopf link. In (d) we show an eigenvalue surface, the topology of which changes at the exceptional points.}
	\label{fig:Fig3}
\end{figure}

As for the time-delay coupled semiconductor lasers considered in \cite{Wilkey2023}, one may use the Lambert $W$ function to solve the eigenvalue equation; however, we find it simpler to make use of the more familiar logarithm function. The eigenvalue equation, $f(z_{nk})=0$, can be written
\begin{align}
	\label{eq:znk}
	z_{nk} = -\frac{i}{\tau} \text{Log}\biggr[
	\frac{i(z_{nk}-z_{mp}^+)(z_{nk}-z_{mp}^-)}
	{2\pi\kappa^2 G e^{i\phi}(z_{nk}-z_m)}  \biggr] + \frac{2n\pi}{\tau}.
\end{align}
Each branch of the logarithm, $n$, specifies a frequency window in which the eigenvalues live. Away from the $\tau=0$ eigenvalues, there is a single eigenvalue associated with each branch of the logarithm $z_n(G,\phi)$. As the phase is tuned, $\phi=0 \rightarrow 2\pi$, these eigenvalues change sheets, $z_n \rightarrow z_{n-1}$, winding down the helical structure associated with the logarithmic branches.  These modes are the teeth of the frequency comb generated by the time-delayed feedback. In the vicinity of the $\tau=0$ eigenvalues, the relevant branch of the logarithm can have more than one solution $z_{nk}(G,\phi)$, and there is interplay between the square root topology of the $\tau=0$ eigenvalues, and the logarithmic topology associated with the time-delay modes. Projected onto the complex plane, the feedback induced modes form a continuous line winding onto one another as $\phi=0 \rightarrow 2\pi$. In Fig. \ref{fig:Fig3}(a) we plot the complex eigenvalues as the phase is tuned using the same system parameters as in Fig. \ref{fig:FreqComb} with $g=10$ MHz. The diagram is a schematic representing the complex band structure with arrows indicating the direction of flow as $\phi$ is tuned.

The critical values of the gain vary with the time delay, but, as for $\tau=0$, tuning $G$ tunes the system between different topological phases having distinct band structures. By plotting $G_c$ versus $\tau$ for each of the EP frequencies, one obtains a topological phase diagram for the system, as shown in Fig. \ref{fig:Fig3}(b), with exceptional arcs (lines of exceptional points) separating regions of parameter space having distinct band structures shown schematically in the phase diagram. Along the exceptional arcs band gaps open or close at critical values of the phase $\phi$. The phase diagram, a central result of this work, is reminiscent of an equilibrium phase diagram with critical fluctuations occurring at the phase boundaries.

The point indicated by a blue star in Fig. \ref{fig:Fig3}(b) is an exceptional nexus (an EP$_3$ that occurs at the merger of two exceptional arcs \cite{Ding2016, Cao2019, Xiao2019, Tang2020, Tang2022, Wang2024, Zhang2025}). Note that the exceptional arcs in the phase diagram are shown for a particular set of system parameters. As one may tune the system to exceptional points for any given system parameters, these exceptional arcs are two dimensional slices of a higher dimensional EP surface \cite{Zhang2019,Zhong2019}. In Fig \ref{fig:Fig3}(c) we show the braiding of the eigenvalues in the region marked \textbf{BII} in the phase diagram with respect to the reference point $z_{ref}(\phi)$. In this region the eigenvalues are knotted into a Hopf link.

Having obtained the eigenvalues, we characterize the topological phases using the surface defined by $H(z=x+iy)$ [Eq. (\ref{eq:H})] whose height depends on the gain in the feedback loop. At fixed gain, as $\phi=0\rightarrow 2\pi$, the eigenvalues trace out level sets of the surface. These level sets, the contours of the surface, are the complex band structures shown in Fig. \ref{fig:Fig3}(a). For fixed $\phi$, as $G \rightarrow 0$, the eigenvalues flow down the surface along the lines of steepest descent.

Rather than working directly with $H(z)$, we consider the surface $\Phi(z) = \ln |H(z)| = \ln 2\pi\kappa^2 G$ shown in Fig. \ref{fig:Fig3}(d). This can be thought of as a two dimensional electrostatic potential with charges $q_{\pm}=-1$ at $z_{mp}^{\pm}$, and $q_m=1$ at $z_m$ (see, for example, Sec. III.6 and III.7 of Ref. \cite{GamelinBook}). As $G$ is reduced, the eigenvalues flow in the direction $\boldsymbol{E}=-\nabla \Phi$, and with $G$ fixed, the eigenvalues circulate in the direction of the orthogonal vector field $\boldsymbol{A} = \hat{z} \times \boldsymbol{E}$ as $\phi=0\rightarrow 2\pi$. The time delay leads to an effective static $\boldsymbol{E}$ field in the $\text{Im}[z]$ direction. Increasing the gain is like raising a water level. The exceptional points occur at critical points of the surface where its topology changes and band gaps open or close in the system's spectrum. Each topological region of the surface corresponds to a distinct topological phase of the system.

\textbf{Conclusion:}
We have shown that gain and a phase shift in a time-delayed feedback loop allow a coupled-mode system to be tuned to resonant exceptional points for any given system parameters. With control of the coupling strength, an EP may be tuned to, or above, the loss-gain threshold of the system. For a given time delay, the gain in the feedback loop can be used to tune the system between distinct topological phases that can be characterized making use of an eigenvalue surface. Critical points of the surface correspond to exceptional points and the topology of the surface distinguishes the phases. With zero time delay, one may characterize the phases using the braid degree of the complex energy bands. One finds phases in which the bands are knotted as one tunes the phase from $\phi=0 \rightarrow 2\pi$.  

Our simple model can be realized experimentally through coupled photonic resonators or a resonator coupled to a magnon mode, and may be useful for spectroscopy, high sensitivity detection, and topological state transfer. The formalism developed here can easily be adopted and applied to more complex systems. Exceptional points often mark qualitative changes in a system's dynamics, such as the transition from underdamped to overdamped dynamics in a simple harmonic oscillator; the dynamics of the topological phases analyzed here remains to be explored. If the gain in the feedback loop is increased above a critical value the linear theory predicts exponential growth of the modes. In reality, nonlinear effects become important opening up a wealth of novel physical phenomena.

\textbf{Acknowledgements:} This work was supported by the University of Manitoba, the Natural Sciences and Engineering Research Council of Canada (NSERC RGPIN 05011-18, RGPIN-2018-05012, and ALLRP 597808 - 24), and the Canadian Foundation for Innovation (CFI) John R. Evans Leaders Fund. We thank Rair Mac{\^e}do, Amy Eden, Alban Joseph, and Mawgan Smith for helpful discussions. We thank Can-Ming Hu for bringing to our attention the exceptional nexus.

\bibliographystyle{apsrev4-2}
\bibliography{FeedbackEPbib}

\vspace{0.2cm}

\input{supplemental}

\end{document}

%% file: supplemental.tex
\onecolumngrid	

\begin{center}
	{\Large\textbf{Supplemental Material}}
\end{center}

\setcounter{section}{0}
\renewcommand{\thesection}{S\arabic{section}}

\setcounter{equation}{0}
\renewcommand{\theequation}{S\arabic{equation}}

\setcounter{figure}{0}
\renewcommand{\thefigure}{S\arabic{figure}}

\section{Input-Output Theory}
\label{ap:IO}

We consider the total Hamiltonian $\mathcal{H}=\mathcal{H}_{sys}+\mathcal{H}_{int}+\mathcal{H}_{bath}$, where the system Hamiltonian is given in Eq. (\ref{eq:Hsys}), the environment is given by
\begin{align}
	\mathcal{H}_{bath} = \sum_{n=1}^2 \int_{-\infty}^{\infty} \hbar \omega b_n^{\dag}(\omega) b_n(\omega)\ d\omega,
\end{align}
and the system-bath interaction is
\begin{align}
	\mathcal{H}_{int} &= i \hbar \int_{-\infty}^{\infty} 
	d\omega  \sum_{n=1,2} \kappa_n 
	[b_n^{\dag}(\omega) a - b_n(\omega) a^{\dag}].
\end{align}
The resonator is coupled to baths at the input and output ports (one and two, respectively) with coupling strength $\kappa_n$ ($n=1, \ 2$). We make use of standard input-output theory to determine transmission through the system \cite{GardinerCollett, GardinerZollerBook}.

The equations of motion for the bath operators are
\begin{align}
	\dot{b}_n = -i\omega b_n + \kappa_n a.  
\end{align}
Integration over the bath modes leads to
\begin{align}
	\int d\omega \ b_n(t,\omega) &= \sqrt{2\pi} b_n^{IN}(t) 
	+ \pi \kappa_n a(t) \qquad\ \  t_0<t
	\\ \nonumber
	\int d\omega \ b_n(t,\omega) &= \sqrt{2\pi} b_n^{OUT}(t) 
	- \pi \kappa_n a(t) \qquad t<t_f,
\end{align}
and the boundary conditions (at time $t$)
\begin{align}
	b_n^{OUT}-b_n^{IN} = \sqrt{2\pi} \kappa_n a,
\end{align}
where the inputs and outputs are defined by
\begin{align}
	b_{n}^{IN}(t) &=  \frac{1}{\sqrt{2\pi}} \int d\omega \  
	e^{-i\omega(t-t_0)} b_n(t_0,\omega) 
	\\ \nonumber
	b_{n}^{OUT}(t) &=  \frac{1}{\sqrt{2\pi}} \int d\omega \  
	e^{-i\omega(t-t_f)} b_n(t_f,\omega).
\end{align}

The equations of motion for the system operators are
\begin{align}
	\dot{a} &= -i \omega_a a -i g m - \pi a \sum_n \kappa_n^2 
	-\sqrt{2\pi} \sum_n \kappa_n b_n^{IN}
	\\ \nonumber
	\dot{m} &= -i\omega_m m - i g a 
\end{align}
In frequency space, 
\begin{align}
	m(t) = \int \frac{d\omega}{\sqrt{2\pi}} e^{-i\omega t} m(\omega) \qquad\qquad 
	m(\omega) = \int \frac{dt}{\sqrt{2\pi}} e^{i\omega t} m(t),
\end{align}
one finds
\begin{align}
	m = S_m g a  \qquad\text{where}\qquad 
	S_m^{-1} = \omega-\omega_m + i\frac{\gamma_m}{2}.
\end{align}
The factor of $\gamma_m$ accounts for intrinsic damping of the magnon mode. In terms of $S_m$, the time evolution of the photonic mode is determined by
\begin{align}
	(\omega - \omega_a + i\frac{\gamma_a}{2} - g^2 S_m )a &=     
	- i \sqrt{2\pi} \sum_n \kappa_n b_n^{IN}  \qquad\ \  t_0 < t
	\\ \nonumber 
	(\omega - \omega_a - i\frac{\gamma_a}{2} - g^2 S_m )a &=  
	- i \sqrt{2\pi} \sum_n \kappa_n b_n^{OUT} \qquad t < t_f.
\end{align}
where
\begin{align}
	\gamma_a = \gamma_{\kappa} + \gamma_{int}
	= 2 \pi (\kappa_1^2+\kappa_2^2) + \gamma_{int},
\end{align}
includes intrinsic damping of the resonator mode as well as damping from the input and output ports. Throughout this paper, the system bath couplings are chosen so that $\gamma_{\kappa}/2\pi = 2$ MHz. Defining
\begin{align}
	z_a = \omega_a -i\frac{\gamma_a}{2}
	\qquad\text{and}\qquad S_{mp}^{-1} = \omega - z_a - g^2 S_m 
\end{align}
the input equation may be written
\begin{align}
	S_{mp}^{-1} a = -i \sqrt{2\pi} \sum_n \kappa_n b_n^{IN}. 
\end{align}

The $S$-matrix determines the resonator output for a given input
\begin{align}
	\boldsymbol{b}^{OUT} = S \boldsymbol{b}^{IN}.
\end{align}
Assuming $\kappa_1=\kappa_2=\kappa$, in the absence of feedback one finds
\begin{align}
	S_{12} = S_{21} = \frac{-i 2\pi \kappa^2 (\omega-z_m)}
	{(\omega-z_a)(\omega-z_m)-g^2}
	\qquad\text{and}\qquad
	S_{11} = S_{22} = 1 + S_{21}
\end{align}
If port one is driven, and the output from port two is fed back into port one with a change of phase and amplitude, then the total input to port one is 
\begin{align}
	b_1^{IN}(t) = b_{1,ext}^{IN}(t) + G e^{i\phi} b_2^{OUT} (t-\tau)
	\qquad\Rightarrow\qquad
	b_1^{IN}(\omega) = b_{1,ext}^{IN}(\omega) + G e^{i\phi} e^{i\omega \tau} b_2^{OUT} (\omega).
\end{align}
where $\tau$ is the time delay in the feedback loop. With feedback the output is determined by
\begin{align}
	b_2^{OUT} = S_{21} b_1^{IN} = 
	S_{21} (b_1^{ext} + G e^{i\phi}e^{i\omega \tau} b_2^{OUT}),
\end{align}
or 
\begin{align}
	b_2^{OUT} = S_{21}^{fb} b_1^{ext} \qquad\text{with}\qquad
	S_{21}^{fb} = \frac{S_{21}}{1-Ge^{i\phi}e^{i\omega \tau} S_{21}},
\end{align}
where $S_{21}^{fb}$ is the result given in Eq. (\ref{eq:S21fb}) of the main text. 

We have made use of linear equations of motion to analayse our coupled-mode system. The results are expected to be valid below a critical value of the gain in the feedback loop above which, according to the linear theory, the system becomes unstable. In reality, nonlinear effects become important \cite{Casteels2017a, Casteels2017b, WangBistability, Iyaro2022, Lee2023}. The modes may saturate, the system may exhibit multistability, or the system may fail to end up in a steady state. Quartic nonlinearities, such as the magnon-Kerr term or nonlinear damping of the cavity mode \cite{Zhang2024}, shift the complex frequencies of the modes. Provided the nonlinearities are weak and the system ends up in a steady state, we expect the qualitative features of the topological phase diagram to remain the same, although the detuning of the system parameters will change the phase boundaries. If the system is not in a steady state, the complex mode frequencies themselves may acquire time dependence, and our topological classification of the band structures may no longer be valid. We leave a detailed analysis of nonlinear effects in this system, such as the analysis of the coupled microresonators carried out in Ref. \cite{Arkhipov2019}, as a subject for future work.

In addition to nonlinear effects, we have neglected the effects of quantum and classical noise. EP sensing has generated considerable excitement \cite{Wiersig2014, WiersigReview, Wu2025}; however, the effects of noise may limit any fundamental sensing advantage \cite{Langbein2018, Lau2018, Zhang2019EPsensing, Chen2019, Wang2020, Wiersig2020, Duggan2022, Anderson2023, Ding2023, Zheng2025, Wiersig2026}. This makes the inclusion of noise an important aspect of the problem \cite{Wiersig2020robust, Smith2022, Kononchuk2022, Li2023, Loughlin2024, Xu2024, Wang2026, Wang2026natp}. In the quantum regime, where one always has intrinsic noise due to quantum fluctuations, coherent feedback control has found a range of applications. It would be of interest to include noise and look into quantum effects in the system studied here.

\section{Eigenvalue Equation and Exceptional Points}
\label{ap:EE}

The poles of $S_{21}^{fb}$ determine the modes of the system [Eq. (\ref{eq:S21fb})]. The denominator of $S_{21}^{fb}$ is given by
\begin{align}
	\label{eq:fz}
	f(z) = (z-z_{mp}^+)(z-z_{mp}^-) + i 2\pi \kappa^2 Ge^{i\phi}e^{i z \tau}(z-z_m) = 0.
\end{align}
With $\tau=0$ we have a quadratic equation with solutions given by Eq. (\ref{eq:zpm}). Exceptional points occur when
\begin{align}
	(z_m-z_{fb})^2+4g^2=0 \qquad\Rightarrow\qquad
	Ge^{i\phi} = \frac{i(z_m-z_a) \pm 2g}{2\pi\kappa^2}.
\end{align}
For any given system parameters, one may use the gain $G$ and phase $\phi$ in the feedback loop to tune the system to exceptional points. The phase shift allows the system to be tuned to exceptional points even if there is a mismatch between the mode frequencies. These eigenvalues exhibit the usual square root topology associated with a two mode non-Hermitian system.

With time delay present, the poles of $S_{21}^{fb}$ are given by
\begin{align}
	\label{eq:EvalEq2}
	e^{i z \tau} = \frac{i(z-z_{mp}^+)(z-z_{mp}^-)}{2\pi \kappa^2 Ge^{i\phi}(z-z_m)}.
\end{align}
Taking the logarithm leads to Eq. (\ref{eq:znk}) of the main text. In addition to the pair of Riemann sheets associated with the square root function, one has an infinite set of Riemann sheets associated with the different branches of the logarithm. These sheets are not independent of one another; there is interplay between them leading to the range of different topological phases shown in Fig. \ref{fig:Fig3}(b).

Exceptional points occur when $f(z) = f'(z) = 0$ \cite{Wilkey2023EP, Longhi2026}, where
\begin{align}
	\label{eq:fzp}
	f'(z) &= 2z - z_m - z_a + i 2\pi \kappa^2 Ge^{i\phi} e^{i z \tau}  
	- \tau 2\pi \kappa^2 Ge^{i\phi} e^{i z \tau} (z-z_m) = 0.
\end{align}
One can easily eliminate the exponential term from Eqs. (\ref{eq:fz}) and (\ref{eq:fzp}) to obtain a cubic equation determining the complex EP frequencies
\begin{align}
	&(z_{EP}-z_{mp}^+)(z_{EP}-z_{mp}^-)-(2z_{EP}-z_m-z_a)(z_{EP}-z_m)
	\\ \nonumber
	&\qquad\qquad\qquad+i\tau(z_{EP}-z_m)(z_{EP}-z_{mp}^+)(z_{EP}-z_{mp}^-) = 0
\end{align}
Having obtained the three EP frequencies, one can use Eq. (\ref{eq:EvalEq2}) to determine the critical values of the gain and phase at which they occur
\begin{align}
	G_ce^{i\phi_c} = \frac{i(z_{EP}-z_{mp}^+)(z_{EP}-z_{mp}^-)}
	{2\pi \kappa^2 e^{iz_{EP} \tau}(z_{EP}-z_m)}.
\end{align}
We see that even with time delay, the gain and a phase shift in a feedback loop can be used to tune a system to non-Markovian exceptional points.

The condition for an EP$_3$ is $f(z)=f'(z)=f''(z)=0$, where
\begin{align}
	f''(z) = 2 -  4\pi \kappa^2 \tau Ge^{i\phi} e^{i z \tau} 
	-i \tau^2 2\pi \kappa^2 Ge^{i\phi} e^{-i z \tau} (z-z_m).
\end{align}
For a given time delay $\tau$, and a given set of system parameters $z_{a,m},g,\kappa$, the exceptional point frequencies and critical values of gain and phase have been determined from the condition $f(z)=f'(z)$. Having obtained these values, one may search for zeros of $f''(z_{EP};G_c,\phi_c)$ to determine if an EP$_3$ is present. For the system considered here, one finds an EP$_3$ when the resonators are degenerate in frequency, $\omega_a=\omega_m$. This is the non-Markovian exceptional nexus marked by the blue star in Fig. \ref{fig:Fig3}(d).

\section{Topological Invariant}
\label{ap:EWN}

In the absence of time delay the effective non-hermitian Hamiltonian governing the system is
\begin{align}
	\mathcal{H}_{eff} = 
	\left[ \begin{array}{cc}
		a^{\dag} &  m^{\dag}   \\
	\end{array} \right] M
	\left[ \begin{array}{c}
		a \\  m \end{array} \right] \qquad\text{where}\qquad
	M = \left[ \begin{array}{cc}
		z_{fb} &  g   \\
		g &  z_m   \\
	\end{array} \right]
\end{align}
and
\begin{align}
	z_{fb}=z_a-i\Sigma \qquad\text{with}\qquad
	\Sigma= 2\pi\kappa^2 G e^{i\phi}.
\end{align}
The topological invariant characterizing the phases follows from
\begin{align}
	W = \frac{1}{2\pi i} \oint_{C_z} d\boldsymbol{z} \cdot \nabla_{\boldsymbol{z}} \ln \det [M(\boldsymbol{z})-z_{ref}(\phi) \mathbb{I}],
\end{align}
where $z \in \mathbb{C}$ is a complex system parameter, in our case $z=Ge^{i\phi}$, and $C_z$ is a closed loop in parameter space. This is equivalent to the definition of the eigenvalue winding number \cite{Ding2022review}, except that the reference point is variable
\begin{align}
	z_{ref}(\phi) = \frac{1}{2} \text{Tr}[M] 
	= \frac{z_a+z_m}{2} - i\frac{\Sigma(\phi)}{2}.
\end{align}
For the control loop we fix the gain and tune $\phi=0 \rightarrow 2\pi$. With fixed gain we may set $z=e^{i\phi}$ and integrate around the unit circle. One then obtains the braid degree defined in \cite{Wang2021nat}
\begin{align}
	\nu(G) = \frac{1}{2\pi i}\int_0^{2\pi} 
	d\phi \ \partial \phi \ln \text{det}[M(\phi)-z_{ref}(\phi) \mathbb{I}]
\end{align}
This gives a distinct topological invariant for each phase of the system.

Assuming the resonators are degenerate in frequency, $\omega_a=\omega_m$, one finds that
\begin{align}
	\text{det}[M-z_{ref} \mathbb{I}] = \lambda_+ \lambda_-,
\end{align}
where the eigenvalues are
\begin{align}
	\lambda_{\pm} = \pm \sqrt{g^2-\biggr(\frac{\delta \gamma}{4}\biggr)^2}
	\qquad\text{with}\qquad \delta \gamma = \gamma_a-\gamma_m + 2 \Sigma
\end{align}
The braid degree is then ($\gamma_{am}=\gamma_a-\gamma_m$)
\begin{align}
	\nu(G) &= \frac{8\pi\kappa^2 G}{2 \pi i} \oint dz
	\frac{(\gamma_{am}+4\pi\kappa^2 G z)}
	{(\gamma_{am}+4\pi\kappa^2 G z)^2-16g^2} 
\end{align}
Performing the integral leads to the result given in Eq. (\ref{eq:EWN}). 

The characterisation of non-Hermitian systems based on the braiding of their complex eigenvalues has attracted considerable interest \cite{Wojcik2020, Hu2021, Li2021, Wang2021nat, Wang2021sci, Wojcik2022, Zhang2023, Rao2024}. In our system, a pair of eigenvalues can be unlinked, or knotted in two different ways as $\phi=0 \rightarrow 2\pi$. Whether or not more complex knots can be formed by introducing additional modes to the system is a promising avenue for future research. In addition to the global braiding of the bands with respect to the synthetic dimension $\phi$, eigenvalues can be braided locally when system parameters are tuned in a control loop around an EP \cite{Patil2022, Chen2022, Hu2022, Zhang2025}. This spectral flow is closely related to the phenomenon of chiral mode swapping, or topological energy transfer \cite{Dembowski2001, Dembowski2004, Lefebvre2009, Uzdin2011, Doppler2016, Xu2016, Schumer2022, ZhangModeSwitch, Lu2025, Lambert2025}; however, further analysis requires knowledge of the eigenstates and the non-adiabatic dynamics of the system, which we have not considered. 

The gain and phase shift in the feedback loop provide suitable control parameters for encircling an EP. The final state of a system after dynamically encircling an EP depends on the direction in which the control loop is performed due to unavoidable non-adiabatic transitions \cite{Uzdin2011}. In the system under consideration, control of the coupling strength allows exceptional points to be tuned to the loss-gain threshold. Although the non-adiabatic transitions are unavoidable, reduced damping of the modes may facilitate topological energy transfer by, for example, allowing greater flexibility in the timing of the control loop. One must, however, take into consideration the fact that we are dealing with non-Markovian EPs and an infinite set of feedback induced pseudo-modes. Whether topological energy transfer can be achieved in such a system remains to be determined.

\section{Complex Band Structures and Topological Phases}
\label{ap:TP}

\begin{figure}[htp]
	\centering       
	\mbox{\includegraphics[width=8.cm]{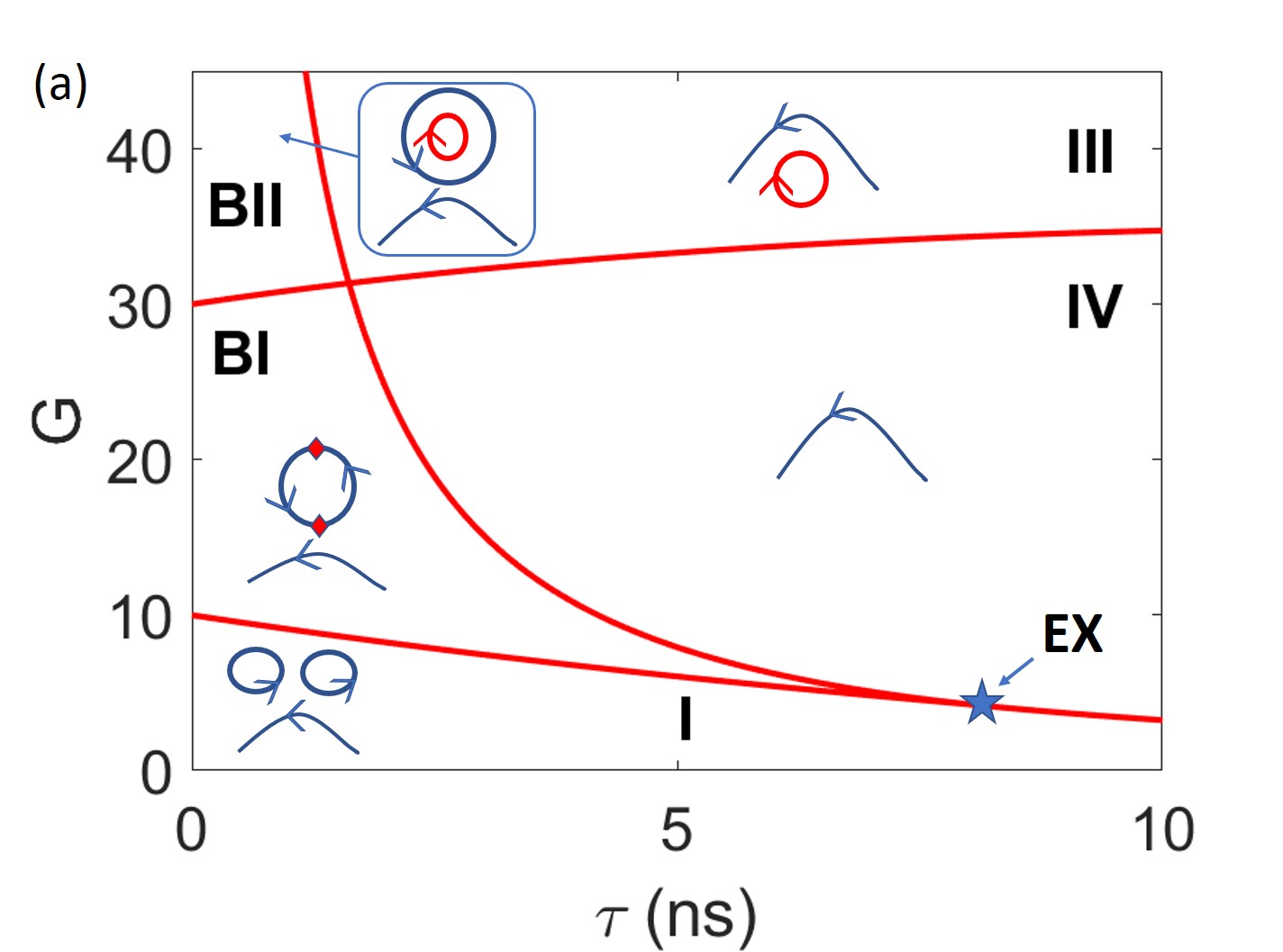}}   
	\hspace{3px}
	\mbox{\includegraphics[width=8.cm]{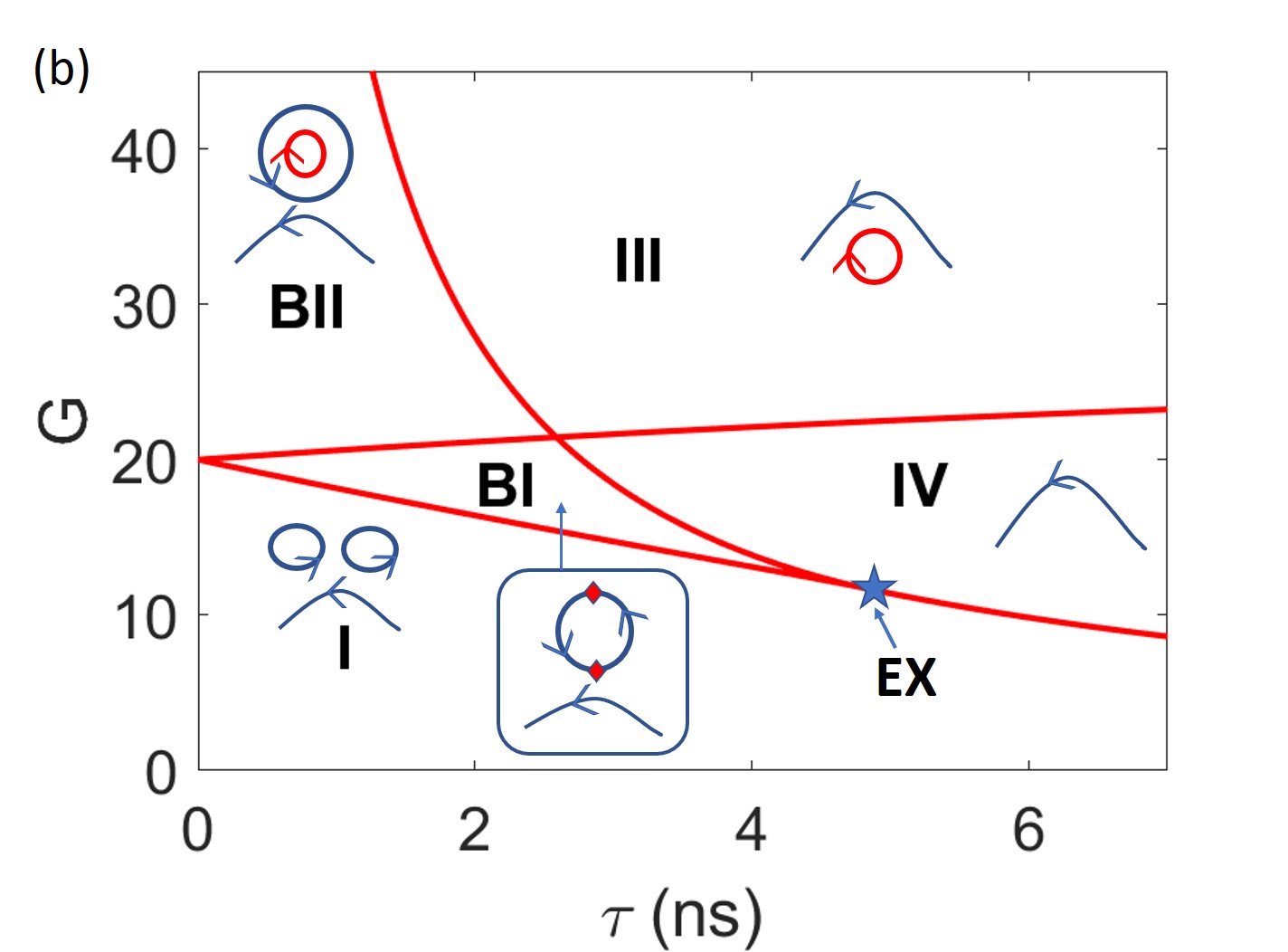}}
	\caption{Topological phase diagram showing regions of parameter space [$(G,\tau)$] having distinct complex band structures separated by exceptional arcs (lines of exceptional points). The diagrams are schematics of the complex band structures with the arrows indicating the direction the eigenvalues flow as $\phi=0 \rightarrow 2\pi$. We consider a pair of degenerate modes $\omega_{a,m}/2\pi=4.8$ GHz with coupling strength $g/2\pi=10$ MHz. In a) the dampings of the modes are $\gamma_a/2\pi=30$ MHz, $\gamma_m/2\pi = 10$ MHz and in b) the dampings of the modes are both set to $\gamma_{a,m}/2\pi=10$ MHz. In the region marked $\textbf{BI}$ the closed loop eigenvalues form an unknot and in region $\textbf{BII}$ they form a Hopf link when viewed relative to their average value. An exceptional nexus, marked by the blue stars in the figures, occurs where pairs of exceptional arcs merge.}
	\label{fig:TPD}
\end{figure}

In Fig. \ref{fig:Fig3}(b) of the main text we have shown a topological phase diagram for a system with mode frequencies $\omega_{a,m}=4.8/2\pi$ GHz and dampings $\gamma_a/2\pi=30$ MHz and $\gamma_m/2\pi = 10$ MHz, with a coupling between modes of $g/2\pi=10$ MHz. The complex energy bands for the system in region \textbf{I} is shown in Fig. \ref{fig:Fig3}(a). Here we show the complex band structures in the other phases, as well as the phase diagram and band structures when the dampings of the modes are equal, $\gamma_a=\gamma_m=10$ MHz. The phase diagrams are shown in Fig. \ref{fig:TPD}. An EP$_3$ (an exceptional nexus \cite{Ding2016, Cao2019, Xiao2019, Tang2020, Tang2022, Wang2024, Zhang2025}), indicated by a blue star in the phase diagrams, occurs at a critical value of $(G_X,\tau_X)=(4.19,8.12 \ \text{ns})$ in Fig \ref{fig:TPD}(a) and  $(G_X,\tau_X)=(11.80, 4.78 \ \text{ns})$ in Fig \ref{fig:TPD}(b). For the equal damping case, with $\tau=0$, the exceptional arcs meet; however, one still has two distinct exceptional points occuring at different critical values of the phase shift in the feedback loop. For $\tau \neq 0$ along each exceptional arc one has a single EP occuring at a critical value of $G$ and $\phi$ for a given $\tau$ except where the exceptional arcs cross and along the line above $\tau_X$ where two exceptional arcs have merged. At these points one has a pair of exceptional points occuring at two distinct values of $\phi$.

\begin{figure}[htp]
	\centering       
	\mbox{\includegraphics[width=6.3cm]{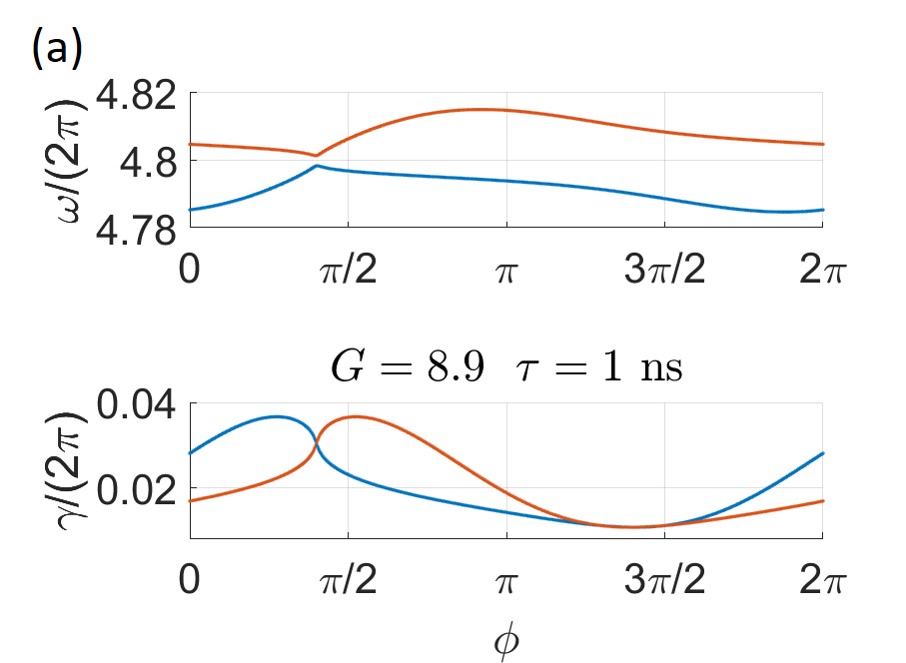}}   
	\hspace{3px}
	\mbox{\includegraphics[width=6.3cm]{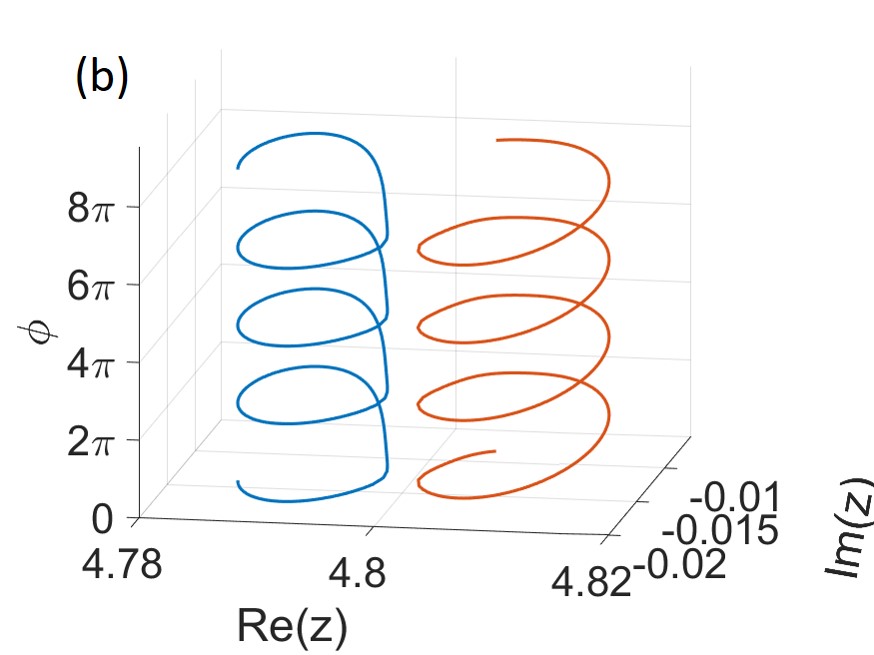}}
	\hspace{3px}
	\mbox{\includegraphics[width=6.3cm]{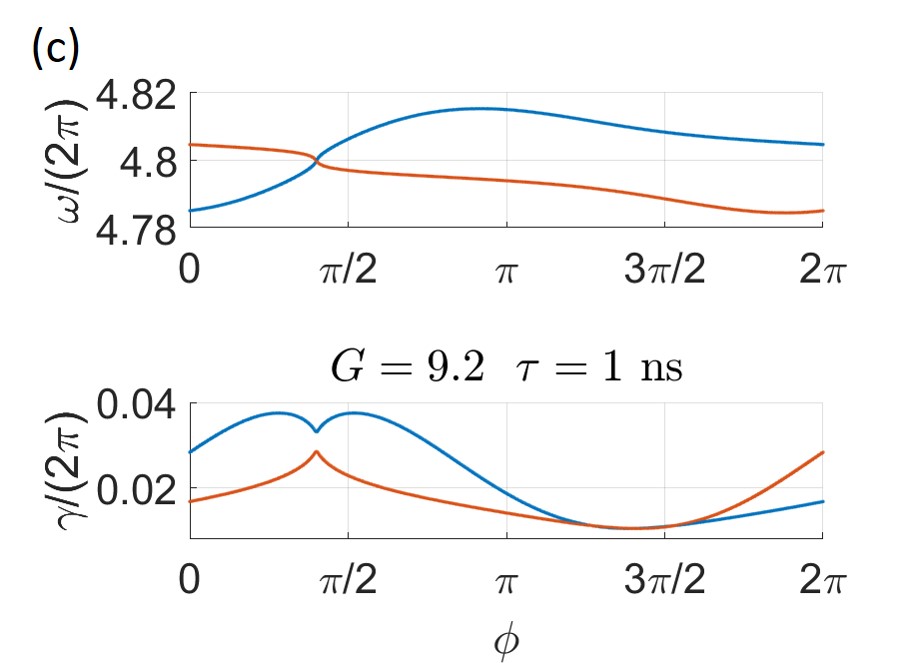}}
	\hspace{3px}
	\mbox{\includegraphics[width=6.3cm]{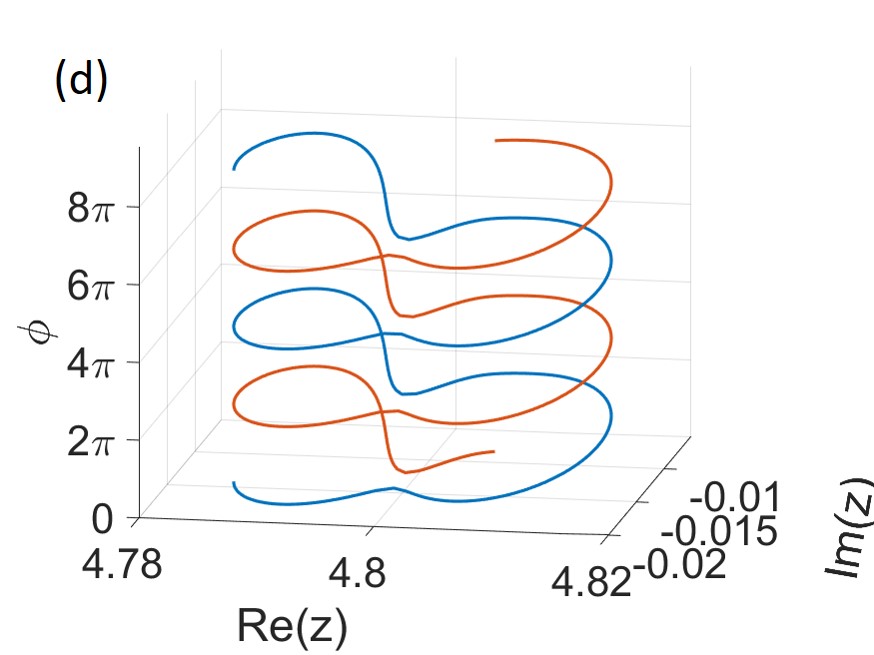}}
	\caption{Complex band structures, $z=\omega-i\gamma/2$, as the system transitions from the $\textbf{I}$ region to the $\textbf{BI}$ region, plotted as a function of the phase shift in the feedback loop, $\phi$. We consider a pair of $\omega_{a,m}/2\pi=4.8$ GHz resonators, with dampings of $\gamma_a/2\pi = 30$ MHz and $\gamma_m/2\pi = 10$ MHz, and a coupling strength of $g/2\pi=10$ MHz, corresponding to the phase diagram shown in Fig. \ref{fig:TPD}(a). In (a) we show the band structure in region $\textbf{I}$. The eigenvalues wind onto themselves, forming closed loops in the plane as $\phi=0 \rightarrow 2\pi$. Panel (b) shows the real and imaginary parts of the eigenvalues as the phase shift is tuned. In (c), the system is in the $\textbf{BI}$ phase. A gap in the real part of the spectrum has closed and a gap in the imaginary part has opened at an EP. The eigenvalues now wind onto one another forming an unknot. The braiding of these eigenvalues as a function of the phase shift is shown in panel (d).}
	\label{fig:Evals}
\end{figure}

At an exceptional point, photonic band gaps open or close. In Fig \ref{fig:Evals}(a) and (c), we consider the complex eigenvalues, $z=\omega-i\gamma/2$, with system parameters corresponding to the phase diagram shown in Fig. \ref{fig:TPD}(a). The complex band structures are shown as the system transitions from the $\textbf{I}$ phase to the $\textbf{BI}$ phase at $\tau=1$ ns (the feedback induced pseudo-modes lie outside the frequency window shown in the figure). We see that as the system transitions from $\textbf{I} \rightarrow \textbf{BI}$, a gap closes in the real part of the spectrum and opens in its imaginary part. The braiding of the eigenvalues is shown in Fig. \ref{fig:Evals}(b) and (d). In phase $\textbf{I}$, the two eigenvalues are unlinked (they have braid degree $\nu=0$ at $\tau=0$), whereas in phase $\textbf{BI}$ the eigenvalues wind onto one another forming an unknot (braid degree $\nu=1$ at $\tau=0$).

\begin{figure}[htp]
	\centering       
	\mbox{\includegraphics[width=5cm]{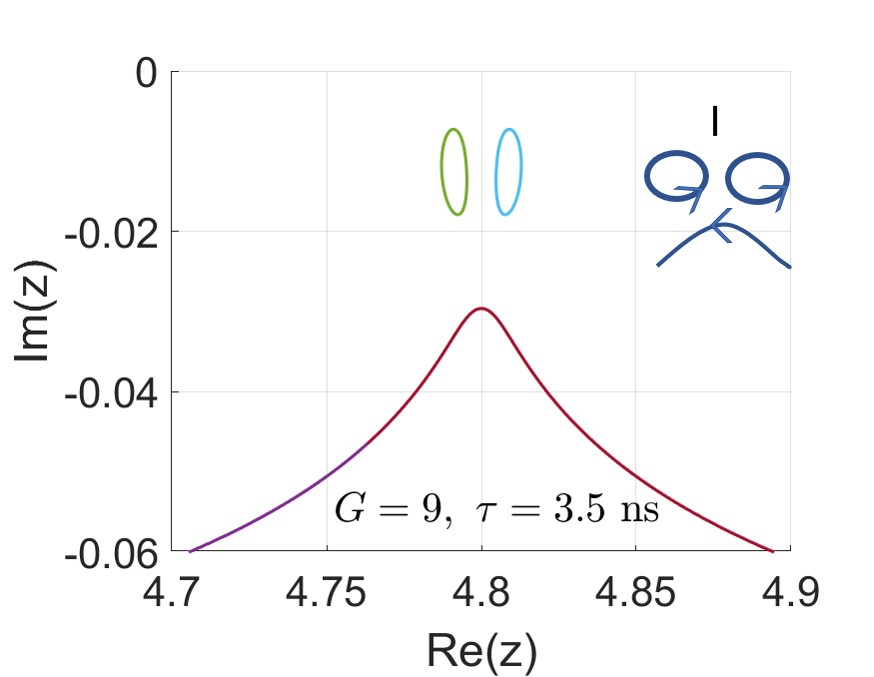}}   
	\hspace{3px}
	\mbox{\includegraphics[width=5cm]{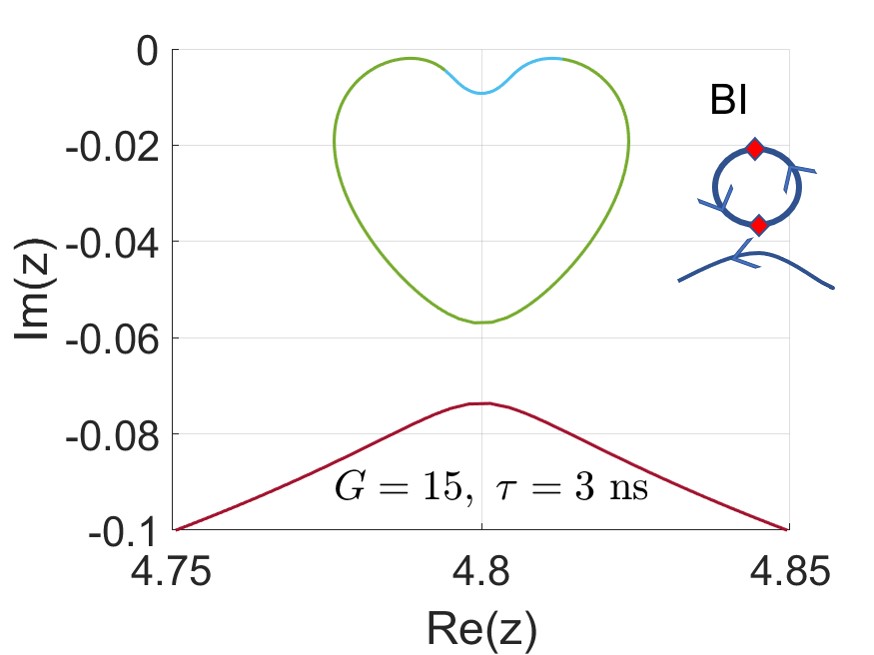}}
	\hspace{3px}
	\mbox{\includegraphics[width=5cm]{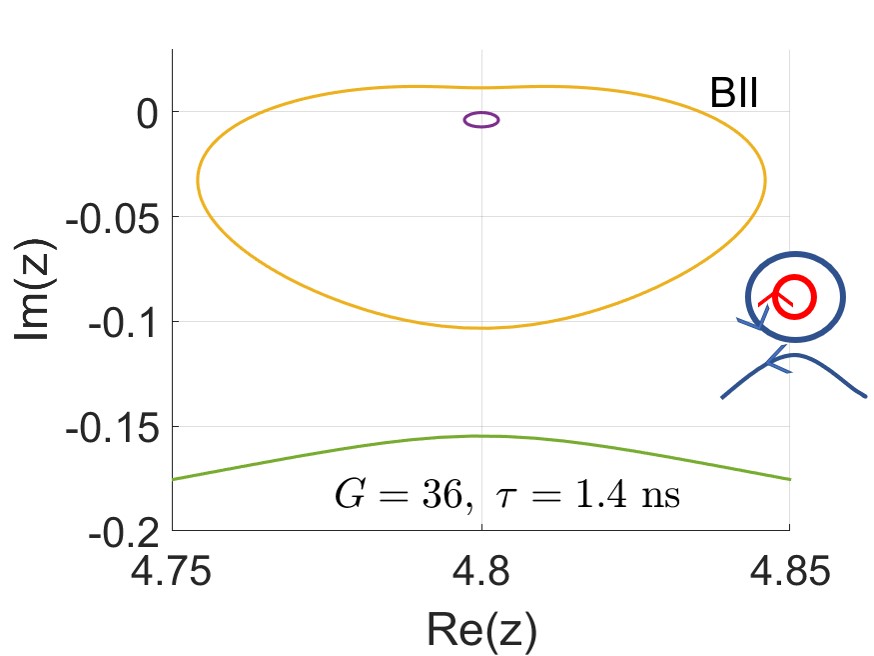}}
	\hspace{3px}
	\mbox{\includegraphics[width=5cm]{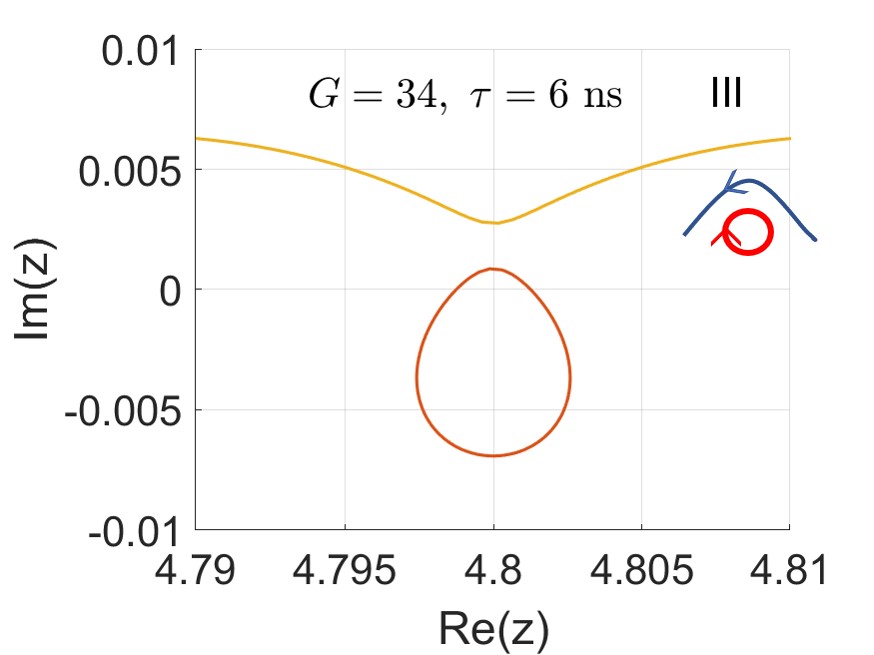}}
	\mbox{\includegraphics[width=5cm]{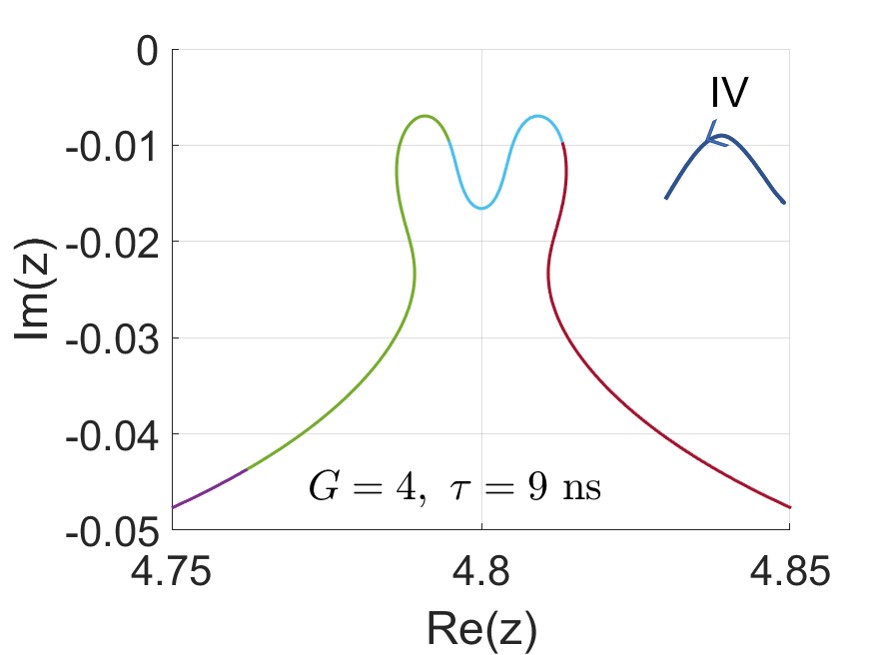}}   
	\caption{Eigenvalues in the five different phases shown in Fig. \ref{fig:TPD}(a). The diagrams are schematics of the distinct band structures occurring in the different topological phases with the arrows indicating the direction the eigenvalues wind as $\phi=0 \rightarrow 2\pi$.}
	\label{fig:eigenvalues}
\end{figure}

\begin{figure}[htp]
	\centering       
	\mbox{\includegraphics[width=5cm]{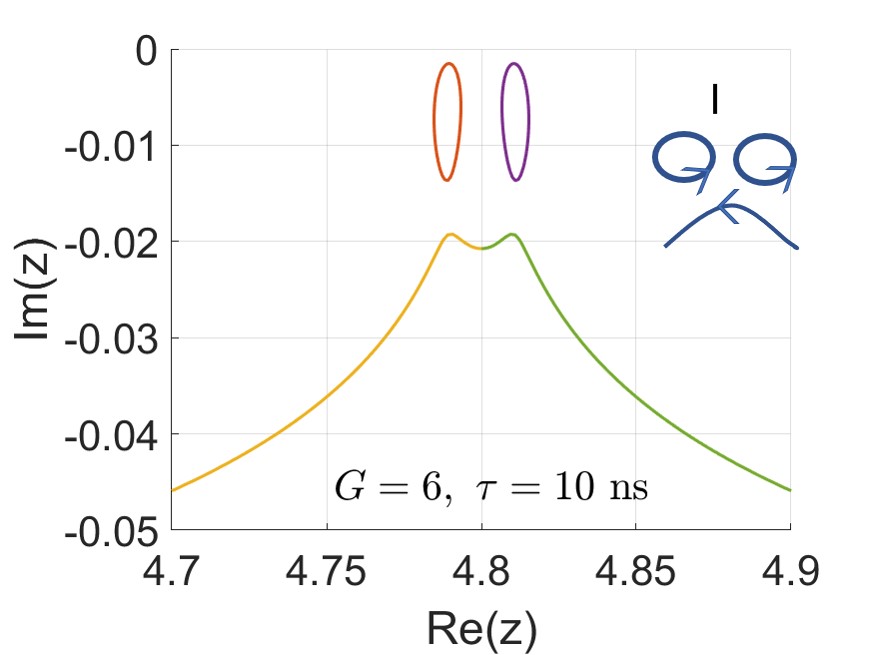}}   
	\hspace{3px}
	\mbox{\includegraphics[width=5cm]{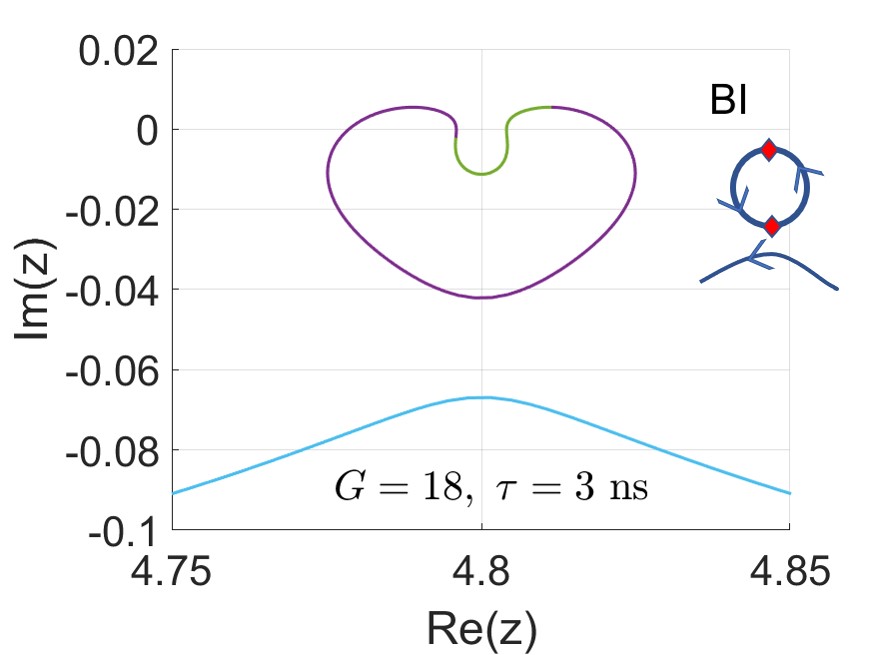}}
	\hspace{3px}
	\mbox{\includegraphics[width=5cm]{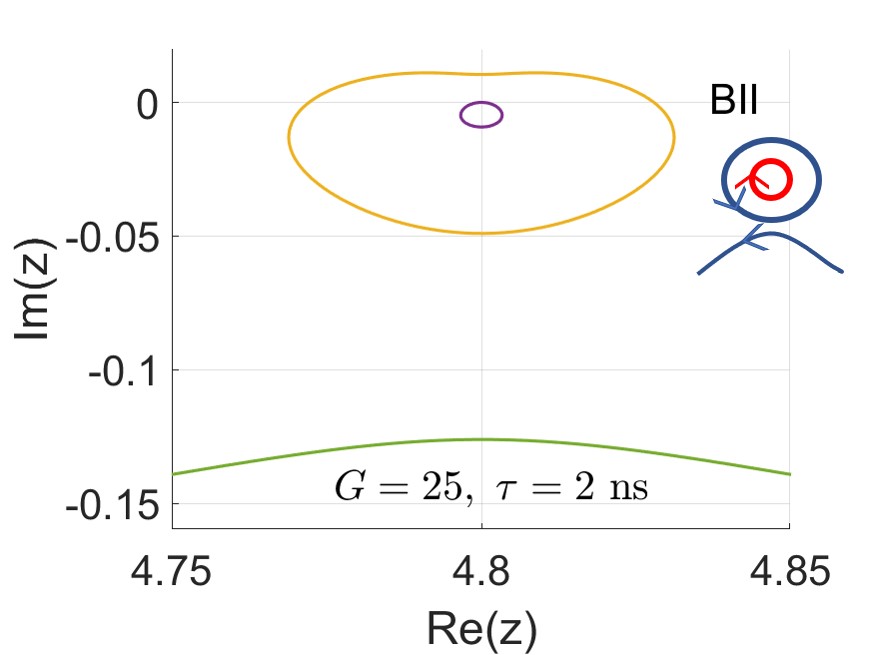}}
	\hspace{3px}
	\mbox{\includegraphics[width=5cm]{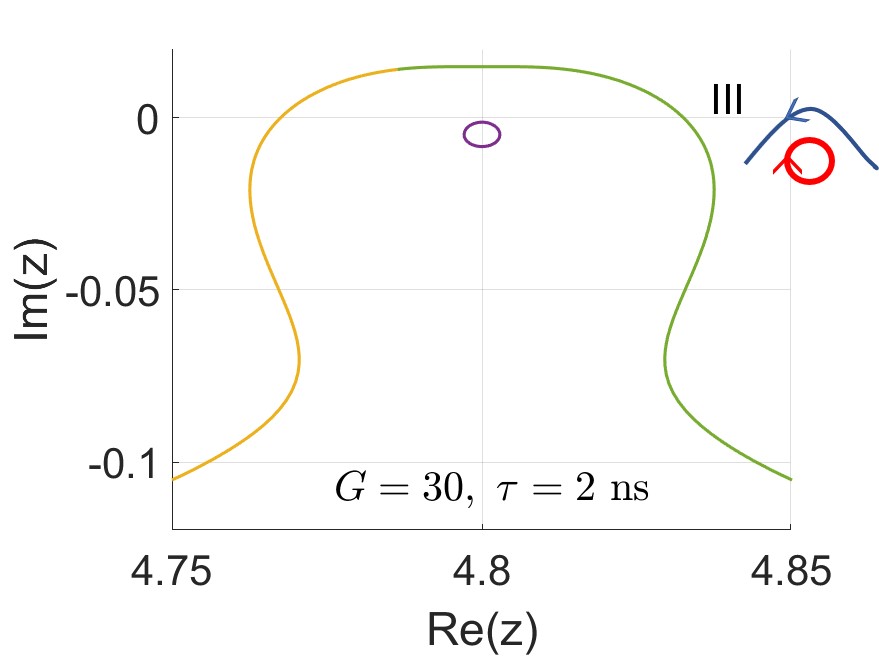}}
	\mbox{\includegraphics[width=5cm]{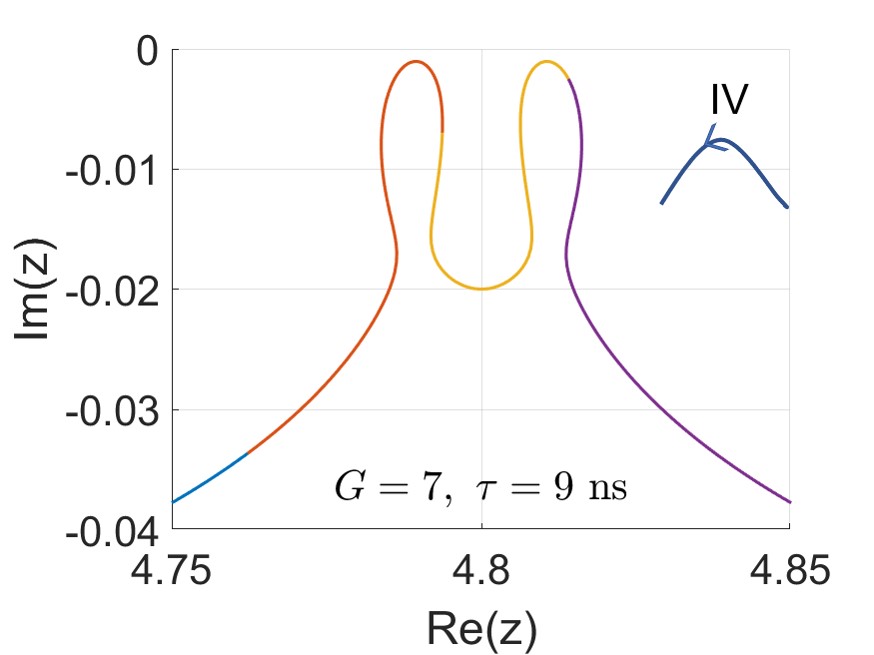}}   
	\caption{Eigenvalues in the five different phases shown in Fig. \ref{fig:TPD}(b). The diagrams are schematics of the distinct band structures occurring in the different topological phases with the arrows indicating the direction the eigenvalues wind as $\phi=0 \rightarrow 2\pi$.}
	\label{fig:eigenvaluesb}
\end{figure}

\begin{figure}[htp]
	\centering       
	\mbox{\includegraphics[width=5.3cm]{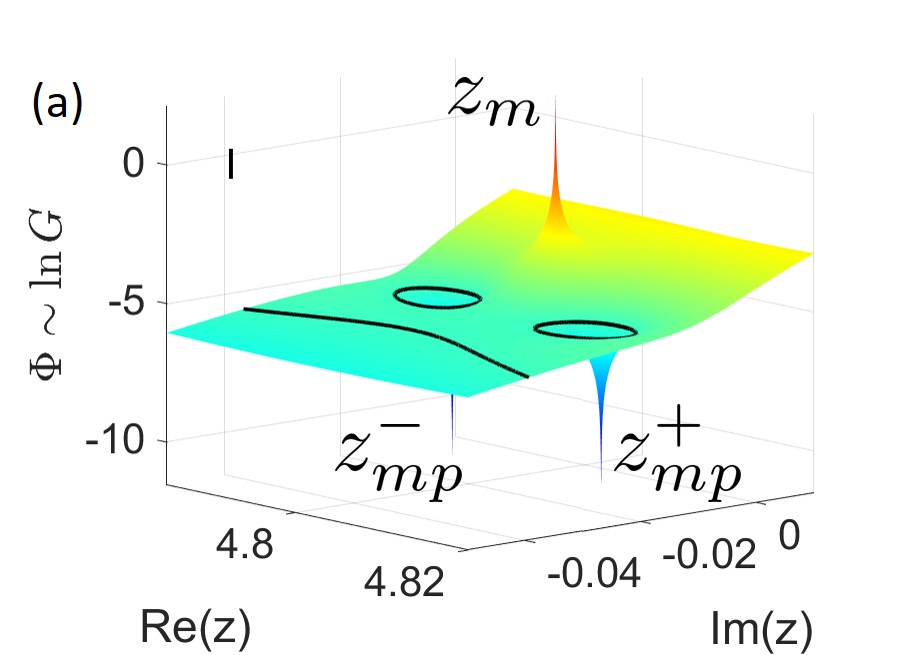}}   
	\hspace{3px}
	\mbox{\includegraphics[width=5.3cm]{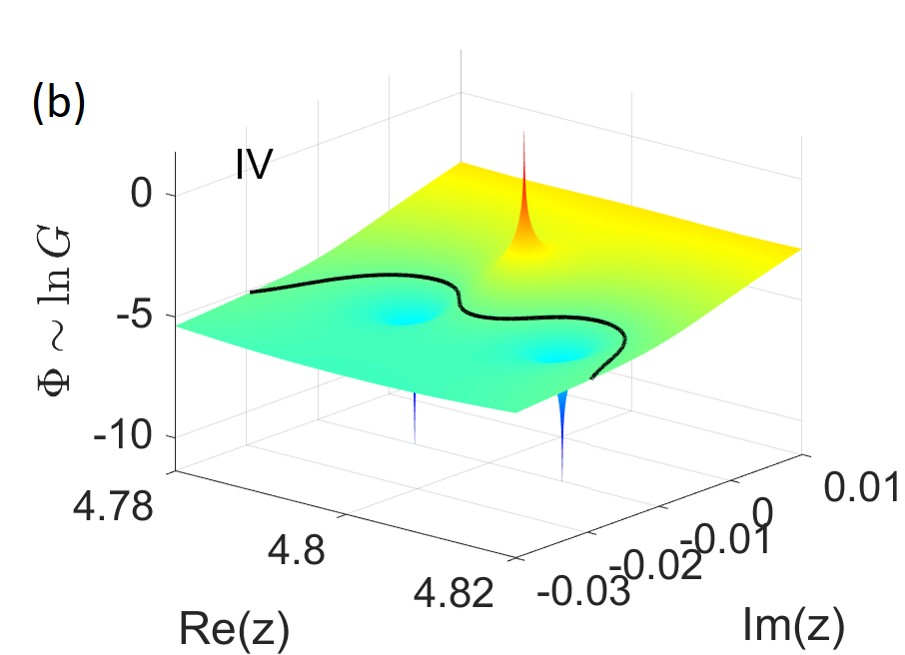}}
	\hspace{3px}
	\mbox{\includegraphics[width=5.3cm]{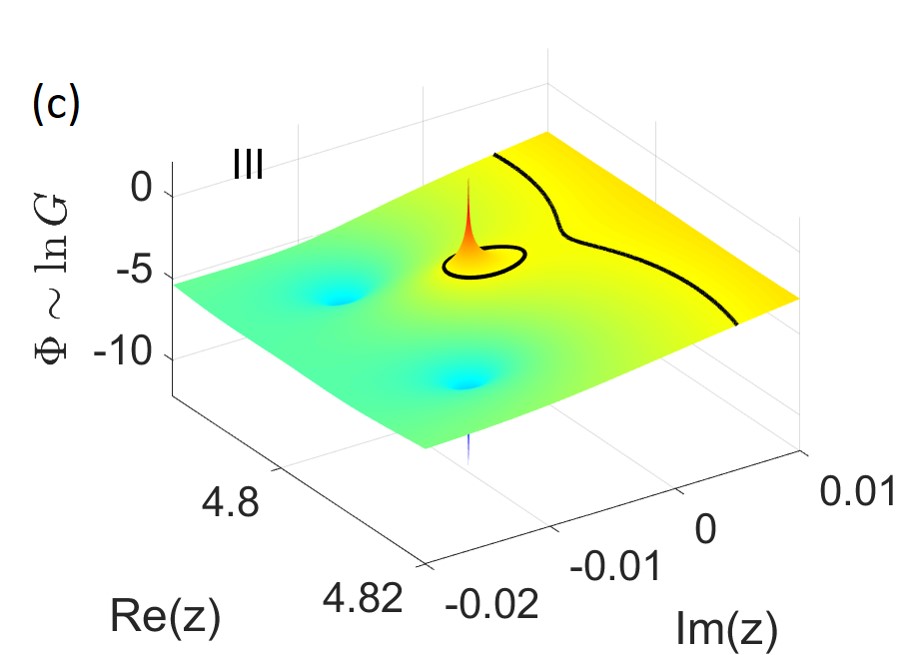}}
	\hspace{3px}
	\mbox{\includegraphics[width=5.3cm]{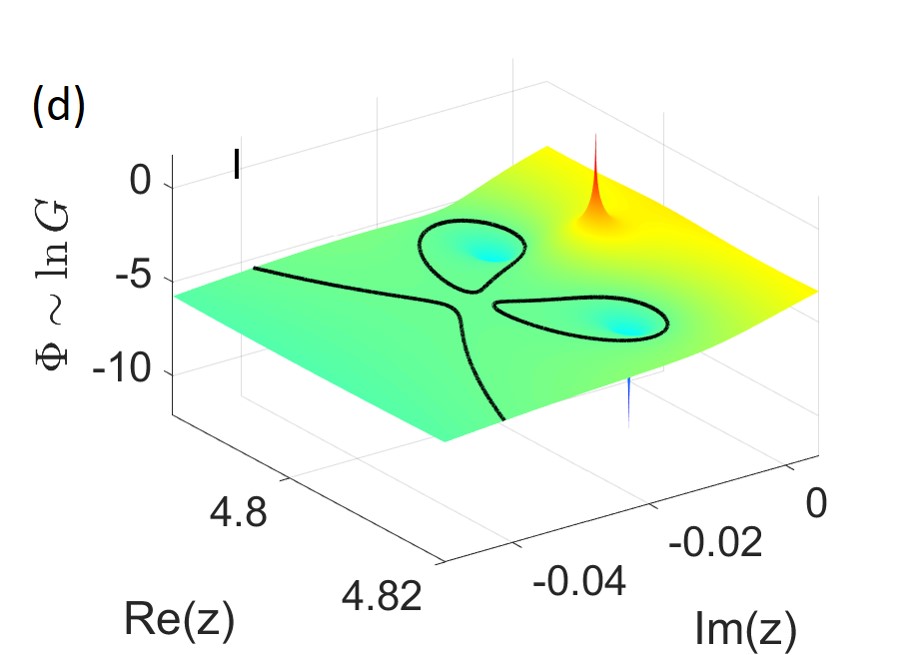}}
	\hspace{3px}
	\mbox{\includegraphics[width=5.3cm]{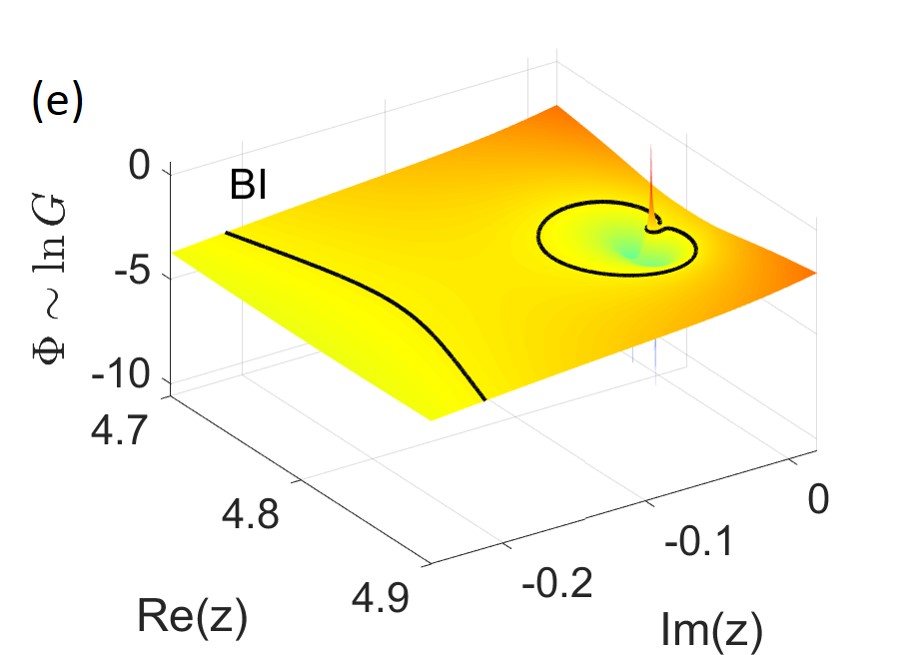}}
	\hspace{3px}
	\mbox{\includegraphics[width=5.3cm]{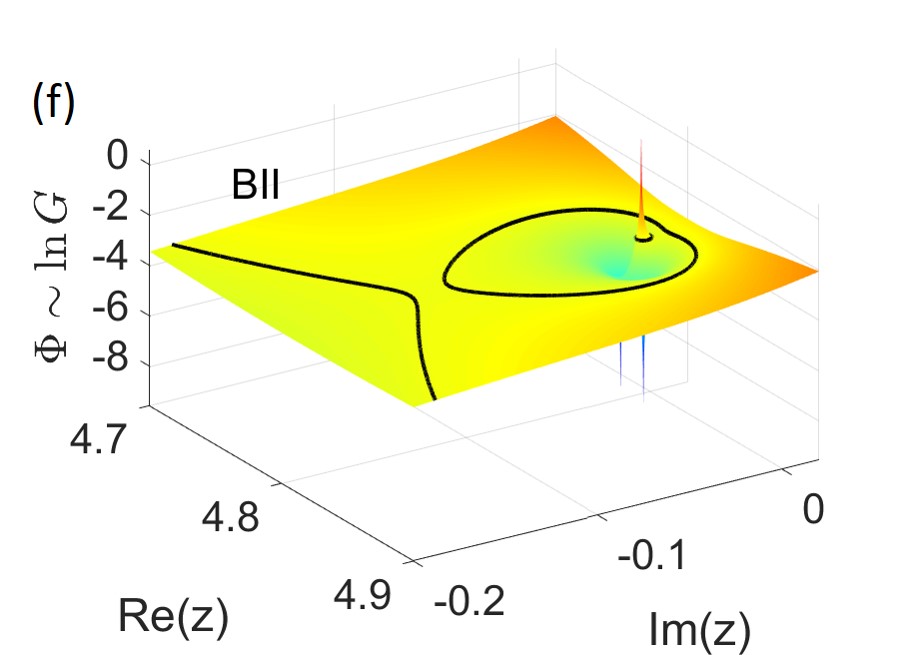}}
	\caption{Eigenvalue surfaces for different values of the time delay, $\tau$, corresponding to the phase diagram shown in Fig. \ref{fig:TPD}(a). In the upper panels we set $\tau=9$ ns. The contour shown in (a) is at $G=3.5$ in phase \textbf{I} of the system where the closed loop eigenvalues form disjoint loops. In panel (b), the gain has been increased to $G=9$ putting the system in phase $\textbf{IV}$, where both closed loop eigenvalues have hybridised with the feedback induced modes. Panel (c) shows the eigenvalue sheet with $G=36$ putting the system into phase $\textbf{III}$. In panel (d), we set $(G,\tau) = (4.23,8.05 \ ns)$, in close proximity to the exceptional nexus where three eigenvalues coalesce. In panels (e) and (f), we reduce the time delay to $\tau=1.5$ ns. In (e), the gain is set to $G=30$ putting the system in the $\textbf{BI}$ phase where the closed loop eigenvalues coalesce and in (f) the system is in the $\textbf{BII}$ phase where the closed loop eigenvalues form concentric circles.}
	\label{fig:EvalSurf}
\end{figure}

In Fig. \ref{fig:eigenvalues}, for each topological region shown in Fig. \ref{fig:TPD}(a), we show the complex band structures projected onto the plane as the phase in the feedback loop is tuned from $\phi=0 \rightarrow 2\pi$, and in Fig. \ref{fig:eigenvaluesb} we do the same for Fig. \ref{fig:TPD}(b). As the system transitions from phase $\textbf{I} \rightarrow \textbf{BI}$, the two closed loop eigenvalues merge forming a single closed loop (the unknot), and going from $\textbf{BI} \rightarrow \textbf{BII}$ the single closed loop pinches together forming two concentric circles. Relative to their average values, the eigenvalues making up the concentric circles form a Hopf link. As the system transitions from the $\textbf{I}$, $\textbf{BI}$, or $\textbf{BII}$ phases into regions $\textbf{III}$ or $\textbf{IV}$, the closed loop eigenvalues merge with the feedback induced pseudo-modes leaving the band structures shown in the figures. Finally, in Fig. \ref{fig:EvalSurf}, we show eigenvalue surfaces discussed in the main text for several different time delays using the same system parameters as in Fig. \ref{fig:TPD}(a). These eigenvalue surfaces provide a convenient means of visualizing the complex energy bands and characterizing the topological phases of the system; however, they do not tell us how the eigenstates evolve as the system parameters are tuned. We leave the non-adiabatic dynamics of this non-Markovian, non-Hermitian system as a subject for future work. 

